# Multi-polar Order Engineering Enables Near-ideal Efficiency in Lead-free Energy Storage Perovskite

*Yongbo Fan[1,2], Wanbo Qu[3], Ke Xu[4], Xiyang Wang[1], Jie Dai[1], Yao Su[5], Yuxin Jia[5], Lin Lei[5], Shuwen Zhu[5], Luwei Peng[1], Yuxuan Yang[3], Saiwei Luan[6,7], Yang Zhang[8], Lei Zhang[6,7], Shuhui Yu[6,7], Molly Meng-Jung Li[1], Weijia Wang[5], Huiqing Fan[5], Haijun Wu[3,] *, Houbing Huang[4,] *, Haitao Huang[1,2] **

1 Department of Applied Physics, The Hong Kong Polytechnic University, Kowloon, Hong Kong, China

2 Shenzhen Research Institute, The Hong Kong Polytechnic University, Shenzhen 518057, China

3 State Key Laboratory for Mechanical Behavior of Materials, Xi'an Jiaotong University, Xi'an 710049, China

4 Advanced Research Institute of Multidisciplinary Science, School of Materials Science and Engineering, and Beijing Institute of Technology (Zhuhai), Beijing Institute of Technology, Beijing 100081, China.

5 State Key Laboratory of Solidification Processing, School of Materials Science and Engineering, Northwestern Polytechnical University, Xi'an 710072, China

6 Shenzhen Institute of Advanced Technology, Chinese Academy of Sciences, Shenzhen 518055, China

7 University of Chinese Academy of Sciences, Beijing, China

8 Electronic Materials Research Laboratory (Key Lab of Education Ministry), School of Electronic and Information Engineering, and Instrumental Analysis Center, Xi’an Jiaotong University, Xi’an 710049, China

* Corresponding authors: wuhaijunnavy@xjtu.edu.cn (H.W.); hbhuang@bit.edu.cn (H. H.); aphhuang@polyu.edu.hk (H.H.)

# Abstract

Toxic lead-based dielectrics dominate high-performance capacitors, creating urgent environmental and supply-chain challenges. We deploy multi-polar order engineering to create an industrially scalable lead-free perovskite achieving simultaneous record efficiency ($\eta \approx 95\%$) and energy density ($12\ \mathrm{J\ cm^{-3}}$). We also use phase-field simulations to guide micro-to-nano domain design to construct switchable polar nano region that delay polarization saturation. Crucially, sub-angstrom electronic state optimization - previously unexplored in energy storage dielectrics - is revealed as pivotal: synchrotron XAS quantifies Nb-O dipole ionicity enhancement via electronic polarization, while atomic-resolution electron microscopy statistically confirms bond-length homogenization and distortion reduction that structurally anchor this effect. This hierarchical atomic-to-electronic control reshapes the electrical microstructure, enabling unified charge dynamics (validated by DRT analysis) that deliver ultrafast field response (<32 ns discharge) and exceptional thermal resilience (< ±4% current fluctuation, 25-150 °C). Fabricated from commodity precursors, our material eliminates the reliance on rare-earth precursors that are common in PLZT production, significantly lowering costs while mitigating environmental impacts. Overall, this work establishes a sustainable pathway for grid-scale power electronics.

# Main Text

## 1. Introduction

The rapid expansion of renewable energy technologies demands high-capacity and efficient energy storage solutions.[1] For alternating current (AC)-powered electrical and electronic systems, fast-charging/discharging components are critical to ensure operational stability.[2] With the booming markets of electric vehicles and consumer electronics, the demand for such energy storage/conversion devices is escalating. Dielectric-based capacitors, featuring ultrafast charging/discharging rates (~μs), represent the state-of-the-art solution, making dielectric materials a focal point in energy storage research.[3-5]

The energy storage performance of dielectrics is quantitively evaluated by two key metrics derived from polarization-electric field (P-E) hysteresis loops: (1) recoverable energy storage density $W_{rec} = -\int_{P_m}^{P_r} EdP$ where $P_m$ is the maximum polarization, and $P_r$ is the remanent polarization; and (2) energy storage efficiency: $\eta = W_{rec}/W_{total}$ where $W_{total} = \int_{0}^{P_m} EdP$. Owing to their electrostatic charge storage mechanism, dielectric capacitors offer superior volumetric stability and longevity over conventional batteries, ideal for maintenance-free applications.

Commercially dominant antiferroelectric $(Pb,La)(Zr,Ti)O_3$ (PLZT) ceramics face mounting sustainability concerns due to lead toxicity.[6-7] Inspired by lead-free successes in piezoelectrics (e.g., $(K,Na)NbO_3$), significant efforts have been devoted to developing eco-friendly alternatives for dielectric capacitors.[8-12] Candidate systems include $(Na_{0.5}Bi_{0.5})TiO_3$-, $BaTiO_3$-, $(K,Na)NbO_3$-, and $BiFeO_3$-based and tetragonal tungsten bronze-structured materials,[13-17] among which $NaNbO_3$ (NN) stands out for its antiferroelectricity driven by a unique superlattice structure, similar to that of PLZT.[7, 15, 18-22] However, existing NN-based systems often rely on complex multi-element doping (e.g., rare-earth, bismuth or precious metal additions) for performance optimization, increasing cost and complicating fabrication.[23-27]

In this work, we demonstrate that high-performance capacitive storage in NN arises from sub-angstrom electronic engineering rather than compositional complexity (**Figure 1**). Leveraging high-energy synchrotron techniques, which were first applied to energy storage dielectric, we reveal how electron-cloud deformation tunes ionicity and bonding states, establishing this sub-ionic control as a critical performance determinant. This represents the first visualization of electron-cloud deformation in ferroelectrics (previously limited to relative atomic displacement), exploiting the electron cloud’s low mass for ultrafast response tuning. Guided by this insight, we synergistically regulate mesoscopic domains, atomic configurations, electronic structures, and electrical microstructures (polarizability/resistivity distributions) to design $(1-x)NaNbO_3$-$x(Ba_{1/3}Ca_{1/3}Sr_{1/3})(Zr_{1/2}Ti_{1/2})O_3$ (NN-$x$BCS; $x$ = 0.00, 0.10, 0.13, 0.16). The $(Ba_{1/3}Ca_{1/3}Sr_{1/3})(Zr_{1/2}Ti_{1/2)}O_3$ (BCS) end member was selected based on a synergistic multi-element strategy, considering not only polar order engineering but also sintering behavior, structural stability, and electronic structure. The multi-cation approach, inspired by high-/medium-entropy ceramic design, promotes densification and grain refinement, enhances relaxor behavior via configurational entropy, and helps stabilize a single-phase perovskite structure within a suitable tolerance factor range.[28-29] Furthermore, the incorporation of wide-bandgap $ZrO_2$ and $TiO_2$ contributes to an increased intrinsic breakdown strength.

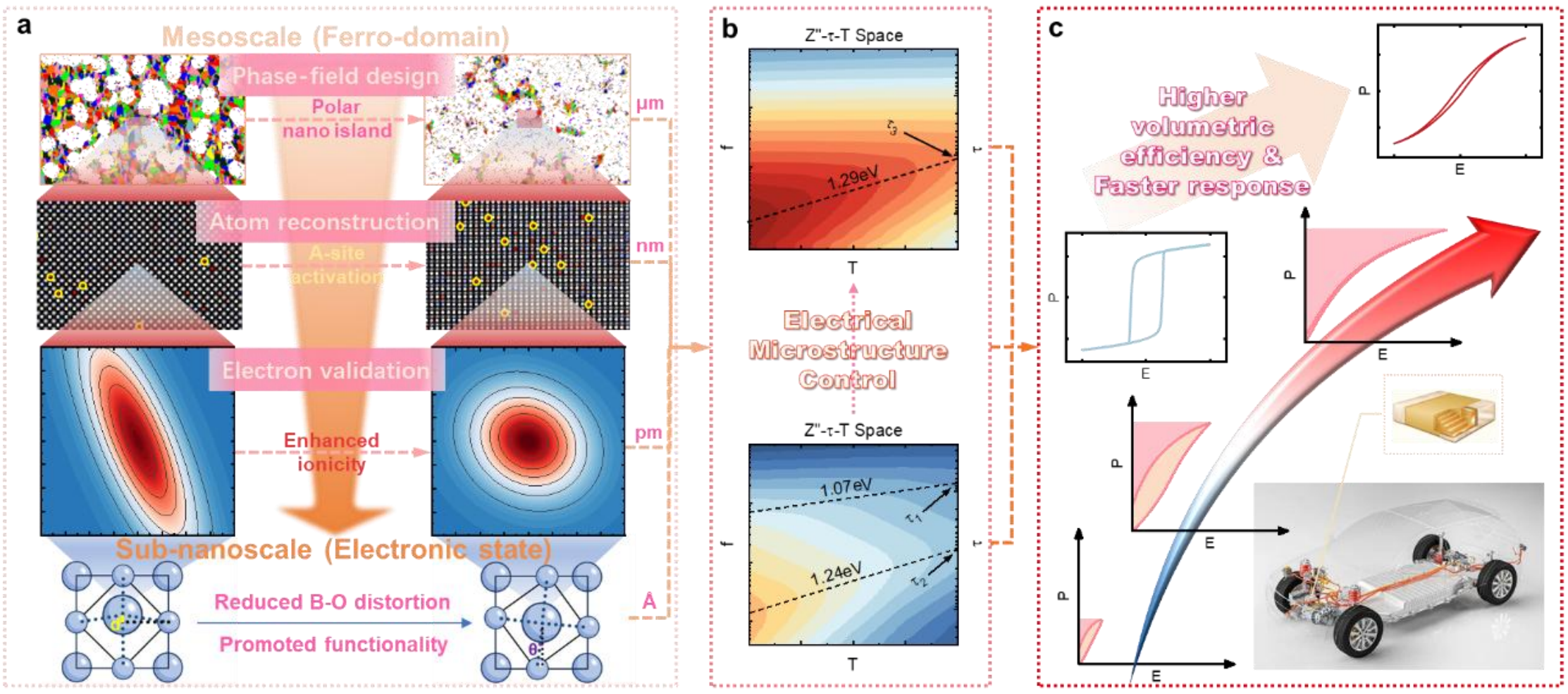

**Figure 1.** Multi-polar order engineering strategy for high-efficiency dielectric energy storage. a) Phase-field simulation guided hierarchical optimization spanning domain structure (polar nano region), atomic configurations (B-site displacement vectors),

electronic polarization (sub-angstrom electron cloud displacement) and crystal structure (modulated distortion). b) Electrical microstructure reconfiguration through chemical tuning (relaxation time unification). c) Achieved high volumetric efficiency and fast response rate for next-generation electric vehicle power electronics.

The resulting lead-free perovskite achieves record $\eta$ ($\approx$ 95%) and $W_{rec}$ (12 J $cm^{-3}$), surpassing commercial PLZT[30-31] while enabling high-demand applications like electric vehicle power electronics (validated via high-field measurements; Figure 1c). In situ impedance spectroscopy, phase-field simulations, synchrotron X-ray absorption spectroscopy (XAS), and atomic-resolution microscopy collectively expose resistivity-modulus coupling - a previously overlooked mechanism governing capacitive energy storage. Critically, using exclusively industrial-grade precursors eliminates cost/scalability barriers. This work pioneers in using electrical microstructure control as a paradigm to optimize functional materials.

# 2. Results and Discussion

## 2.1 . Nano/Micro Polar Order Design

With the phase-field simulations, we designed dielectric materials by controlling polar order - the origin of its energy storage performance (**Figure 2**). A thermodynamic potential function for NN and BCS was constructed based on prior work.[7, 32] Exploiting the computational power, we control the ratio of BCS phase within the NN matrix, and tune the nano/micro assembly of polar orders, domain configuration conveniently, to achieve a tailored highly reversible polar nano-region (HRPNR) state (Figure 2a). P-E loops for specific polar states were visualized by projecting the polar vectors onto crystallographic planes (Figure S1 and Figure S2, Supporting Information), and then solving the time-dependent Ginzburg-Landau (TDGL) equation in a stepwise manner. Simulations of polarization direction distributions across all crystalline axes revealed a clear trend of domain segmentation with increasing $x$ (Figure 2a). Domains experience a decrease in sizes and a separation with each other by paraelectric regions. Zooming into a region of 20×20 $nm^2$ (polarization vectors projected onto the $x$-$y$ plane), this trend and its implication on nanoscale polar order (polarization direction/magnitude), became pronounced (Figure 2a). The constructed HRPNRs provide a pre-requisite for an elevated breakdown strength ($E_b$) and delayed polarization saturation, enabling an enhanced overall energy storage property.

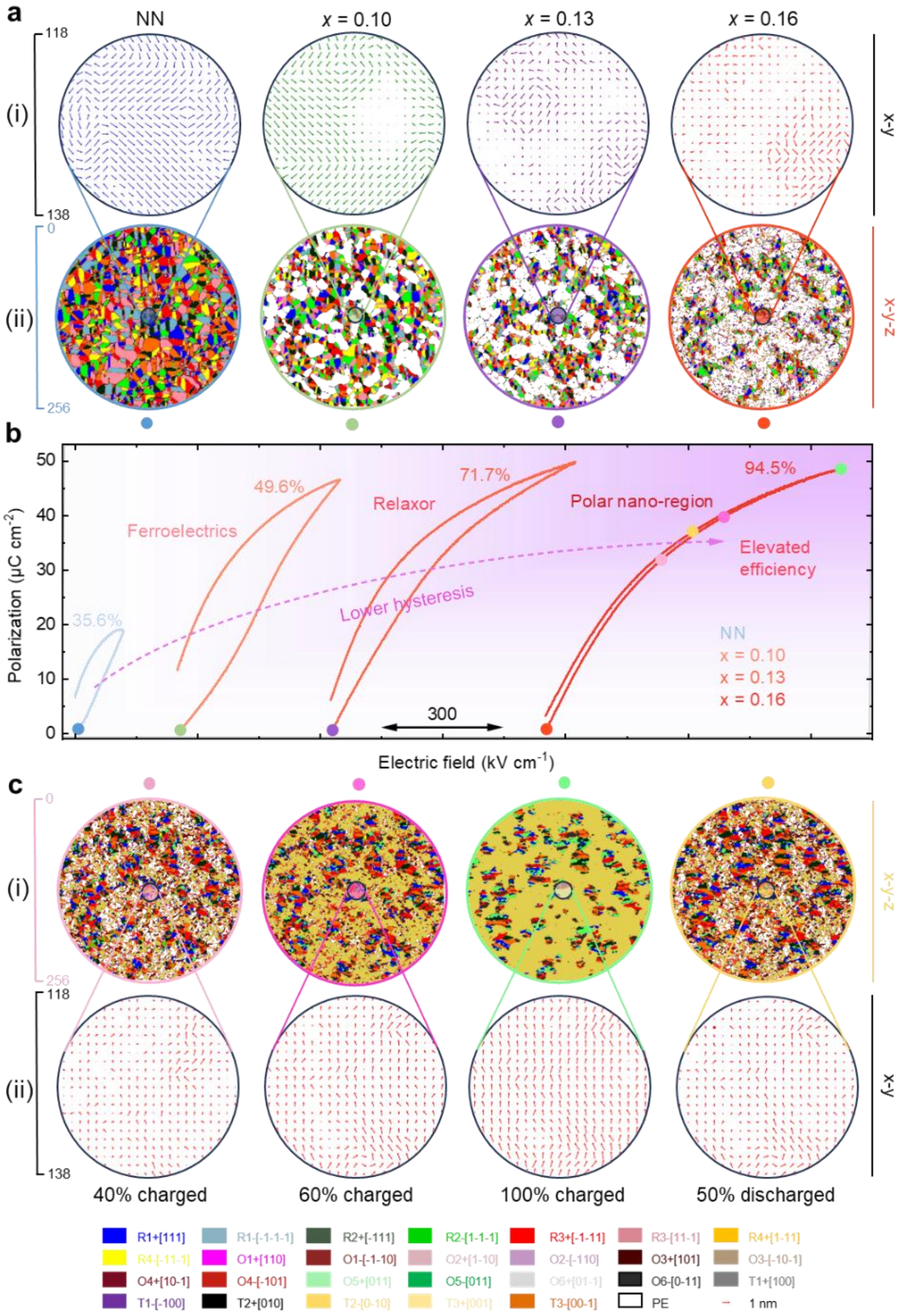

**Figure 2.** Nano/micro polarization assembly design for enhanced performance. a) Cross-section view of composition-dependent phase-field modeling of polarization (i) magnitude and (ii) direction distribution in a spherical region with $6.6×10^4$ $nm^3$ in volume of NN-$x$BCS. b) $P$-$E$ loops of NN-$x$BCS, with the enhancement in performance, polar types, and point of which simulation has predicted the polar phase morphology,

indicated in the graph. c) *In-situ* electric field dependent polar phase evolution by phase-field modeling, with polarization (i) direction and (ii) magnitude distribution in a region with $6.6×10^4$ $nm^3$ in volume for NN-0.16BCS. Reversibility is indicated by comparison of domain assembly of the material at 40% charged, 60% charged, 100% charged, and 50% discharged states.

Not only the domain configuration of a specific composition is of significance for its energy storage performance, but also the field-dependent polarization response, especially the high-field charge-discharge behavior. To tackle this, we have studied the *in-situ* evolution of the polar order state of our optimized composition ($x = 0.16$) in detail, giving a clear picture of the origin of the enhanced properties (Figure 2c). Initially, polar directions were scattered, with low bulk polarization magnitudes. As the electric field increased, nano-domains merged into macrodomains and aligned with the field direction, increasing polarization magnitude (Figure 2a-c). Finally, most domains in the material coalesced into the $R4^+[1^-11]$ phase, with polar magnitude reaching its maximum. Further increasing the electric field results in electrical breakdown. The field is then gradually withdrawal. The 50% discharged polar states of material show good reversibility both in terms of macroscopic performance and on the nano/micro level, confirming the origin of the high $\eta$ of $x = 0.16$.

The low $\eta$ and high remanent polarization of pristine NN are mainly results of the ferroelectricity (FE)/antiferroelectricity (AFE) competition, evidenced by the opening of bipolar P-E loop and the corresponding current-field loop (Figure S3, Supporting Information). Reducing FE stability minimized remanence and energy loss, leading to enhanced $\eta$, as demonstrated by composition- and field-dependent performance (Figure S4 and Figure S5, Supporting Information). These results confirm the success of the phase-field design in NN-$x$BCS. This design is broadly applicable to ferroelectrics, as it targets universal domain/polar-order configurations.

## 2.2 (Sub-)Atomic level Polar Order Assembly

In the following section, the phase-field designed three-dimensional nano domain configuration is validated by electron microscopy, and more subtle information on sub-atomic level electronic structure shine light on pm scale polar order assembly via combined synchrotron analyses. The overall structural molar entropy (R) is tuned from low to middle upon BCS incorporation. R for all doped compositions are all around 1, indicating that entropy is not a primary driver for the performance enhancement (Figure S6a, Supporting Information). Tolerance factor remained below 0.97 for all samples, suggesting an octahedral tilting stabilized perovskite structure (Figure S6b, Supporting Information). Tilting generated a robust superstructure, persistent across the FE-paraelectric transition (Figure S7 and Figure S8, Supporting Information) of NN-$x$BCS. The temperature-dependent dielectric spectra (Figure S8, Supporting Information) confirm a progressive transition into a relaxor state with increasing $x$, characterized by a diffused and frequency-dispersive permittivity response. This evolving relaxor nature is instrumental in achieving the outstanding thermal stability of the energy storage properties.

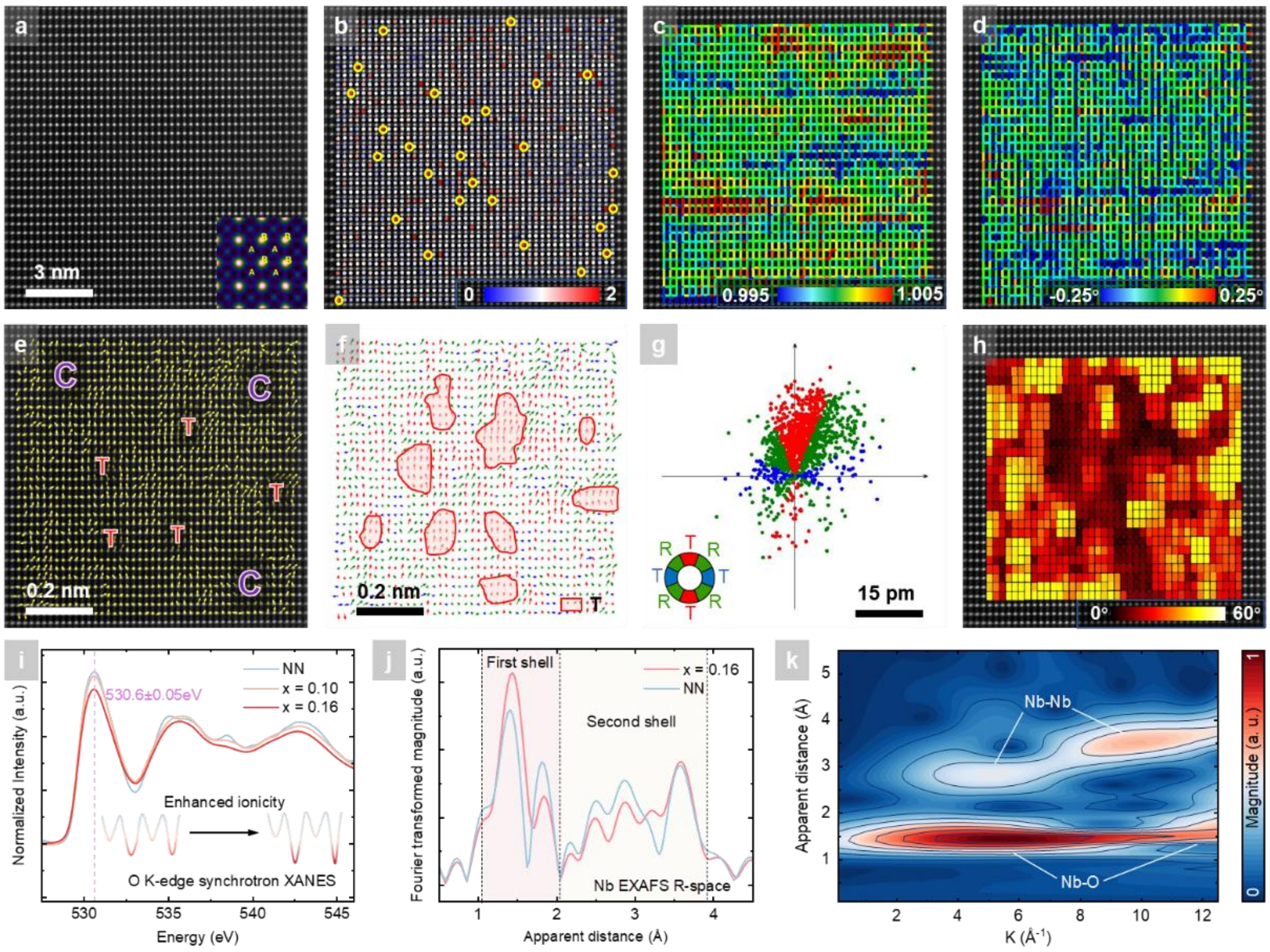

**Figure 3.** Atomic-level polar characteristics of $x = 0.16$ and electronic structure of NN-$x$BCS. a) HAADF-STEM image along the $<100>_C$ direction. Inset is a schematic for the relative position of perovskite A/B sites in the image. b) A-site intensity mapping. Yellow circles denote sites with significant contrast fluctuations, indicating possible

element substitution (Ba/Ca/Sr → Na) at these sites. c) B-site bond length fluctuation mapping. d) B-site bond angle fluctuation mapping. e) Atomic displacement mapping with monochromatic arrows overlaid on HAADF-STEM image. f) Extracted atomic displacement mapping highlighting T phase PNRs in positive $y$-axis direction. g) Statistical distribution of polar vector magnitude and angles. h) Spatial distribution of PNR phase boundary angles. i) Synchrotron XANES spectra of NN-$x$BCS. Inset: Schematic illustrating the enhanced bond ionicity inferred from the reduced edge jump intensity. j) Comparison of Fourier transformed EXAFS spectra of NN and $x = 0.16$, with two clusters of bonding ions identified around central $Nb^{5+}$. k) Wavelet transform analysis for Nb K-edge synchrotron EXAFS spectrum of $x = 0.16$.

The microstructure of the material is optimized upon BCS modification, with large grain of tens of micrometers in size and pores for pristine NN, and refined grains < 3 μm in diameters for $x = 0.16$ (Figure S9, Supporting Information). The refinement of grain size with increasing BCS content plays a critical role in enhancing the $E_b$ of NN-$x$BCS ceramics. As the average grain size decreases, the increased density of grain boundaries effectively hinders the propagation of electrical breakdown paths and promotes a more uniform distribution of the electric field.[26, 33] This microstructural refinement is a key factor contributing to the superior $E_b$ and overall energy storage performance achieved in the optimized compositions. A homogeneous distribution of the host and doped elements is present in $x = 0.16$ as well (Figure S10, Supporting Information). The final chemical compositions of the sintered ceramics were verified by Inductively Coupled Plasma Optical Emission Spectroscopy (ICP-OES).[34] The measured stoichiometry for most metallic elements closely matched the nominal design, with deviations under 1%, confirming effective suppression of volatile element loss. It is noted that the measured Zr content was lower than anticipated. This is likely attributable to the Zr-containing phases not fully digested during the acid preparation for ICP-OES, a known challenge in quantifying Zr in complex oxides. Nevertheless, the overall agreement for the majority of constituents validates that the synthesis process robustly yields the targeted solid solution (Table S1, Supporting Information).

Building on average structural insights, we probed atomic-scale local domain configurations to elucidate performance optimization. Atomic-level polar characteristics were derived from high-angle annular dark-field scanning transmission electron microscopy (HAADF-STEM) images through custom computational algorithms, enabling direct comparison between pristine NN and optimized $x = 0.16$ (**Figure 3** and Figure S11, Supporting Information). As indicated by A site intensity mapping, the average magnitude of intensity has decreased, with the number of relatively high fluctuation site increased, showing a homogeneous distribution of possible Ba/Ca/Sr substitution sites (Figure 3b and Figure S11b, Supporting Information). Concurrently, an increase in structure distortion is manifested by an increased fluctuation in bond length and bong angle distributions (Figure 3c d and Figure S11 c d, Supporting Information). The BCS induced structural distortion is found to be distributed evenly across the crystal lattice of $x = 0.16$ (Figure 3c d). B-B distances were found to be fluctuating in a range between 98.0-102.0 % and 99.5-100.5% of their average distances for NN and $x = 0.16$, respectively. B-B connection line angles were found to be fluctuating in a range of ±1° and ±0.25° for NN and $x = 0.16$, respectively. Crucially, atomic polar vectors network in local crystal structure underwent fundamental reorganization: 1. The polar matrix itself transform from positive $x$-axis-oriented T phase dominant, to a mixed state with a mixture of C and R phases. 2. The positive $y$-axis-oriented PNRs emerge as atomic-scale determinants of enhanced performance. (Figure 3e-g and Figure S11e-g, Supporting Information). This multi-directional domain architecture exhibited >2-fold greater domain wall angular fluctuations than NN, facilitating rapid domain reorientation during electric field application/withdrawal and leading to enhanced $\eta$. (Figure 3h and Figure S11h, Supporting Information).

The polar vector distributions obtained from phase-field simulations (Figure 2a,c) show similar trend with the atomic-scale polarization mapping derived from HAADF-STEM (Figure 3e–h and Figure S11e-h, Supporting Information). Both approaches reveal the evolution from a uniform ferroelectric state to a multi-directional polar nano-region (PNR) configuration with increasing BCS content. In particular, the simulated sub-nanometer fluctuation of polar directions aligns well with the statistical distribution of atomic displacements measured experimentally, validating the role of local polarization disorder in enhancing reversibility and energy storage efficiency.

(Sub-)atomic-scale electronic and structural evolution in NN-$x$BCS is revealed by quantitive analysis of synchrotron X-ray absorption spectroscopy and HAADF-STEM results. X-ray absorption near edge structure (XANES) spectra (Figure 3i and Figure S12, Supporting Information) show consistent absorption edge positions across compositions, while intensity attenuation with increasing $x$ signifies enhanced Nb-O bond ionicity within preserved short-range order.[35] This electronic structure change is corroborated by extended X-ray absorption fine structure (EXAFS) analysis.[36] Fourier transformed EXAFS spectra (Figure 3j) demonstrate systematic peak shifts at two critical distances: (i) The 1-1.6 Å peak (Nb-O coordination) shifts rightward by 0.03 Å, directly evidencing elongated Nb-O bonds that enhance local dipoles. (ii) The 1.6-2.1 Å peak (Nb-Nb correlations) shifts rightward by 0.03 Å, indicating reduced B-B bond distortion from chemical pressure relief. Wavelet transform (WT) analysis of the Nb K-edge EXAFS for $x = 0.16$ (Figure 3k) and NN (Figure S13, Supporting Information) provides complementary insights: The intensified WT signal for the Nb-O shell confirms reduced bond length disorder, while the attenuated WT intensity for the Nb-Nb/Na path reflects increased positional disorder in the secondary coordination sphere. These findings align with statistical HAADF-STEM quantification: B-B bond lengths contract by 0.01 nm, and the full width at half maximum (FWHM) of B-B bond angles distribution narrows by 0.025°, collectively confirming the reduced B-B lattice distortion in smaller unit cells (Figure S14, Supporting Information). Critically, these structural changes - elongated Nb-O bonds with homogenized lengths and reduced lattice dimensions - validate the structural model in Figure 1a and establish a dual enhancement mechanism:[37] The strengthened ionicity elevates intrinsic dipole moments, while the reduced steric constraints accelerate polarization switching. This atomic-to-electronic multi-polar order engineering directly enables the breakthrough $\eta$

≈ 95% efficiency.

## 2.3 Electrical Microstructural Optimization

To elucidate the unique electrical microstructure enabling ultrahigh $\eta$ in NN-$x$BCS, we resolved *in-situ* electrochemical impedance spectroscopy (EIS) of the materials with multiple analytical techniques (**Figure 4**). Wide-frequency EIS spectra were collected at optimized temperature ranges to reveal the distinctive electrical microstructures (Figure 4a b and Figure S15, Supporting Information)[23, 26]. Distribution of relaxation times (DRT) analysis of geometrically corrected data accurately depicted the impedance responses, while extracting the characteristic relaxation time $\tau$ (Figure S16, Figure S17 and Table S2, Supporting Information). Although the distribution function $\gamma$ depends on processing algorithms, the characteristic $\tau$ peak positions remained algorithm-independent. This is confirmed by the value of the intersection point of peak position extended line and $\tau$ axis being the same as the characteristic $\tau$ values extracted by the DRT analysis (Figure 4c e f). Minor peaks at high $\tau$ arose from algorithm parsimony and were unrelated to material’s electrical components (Figure 4c).[38]

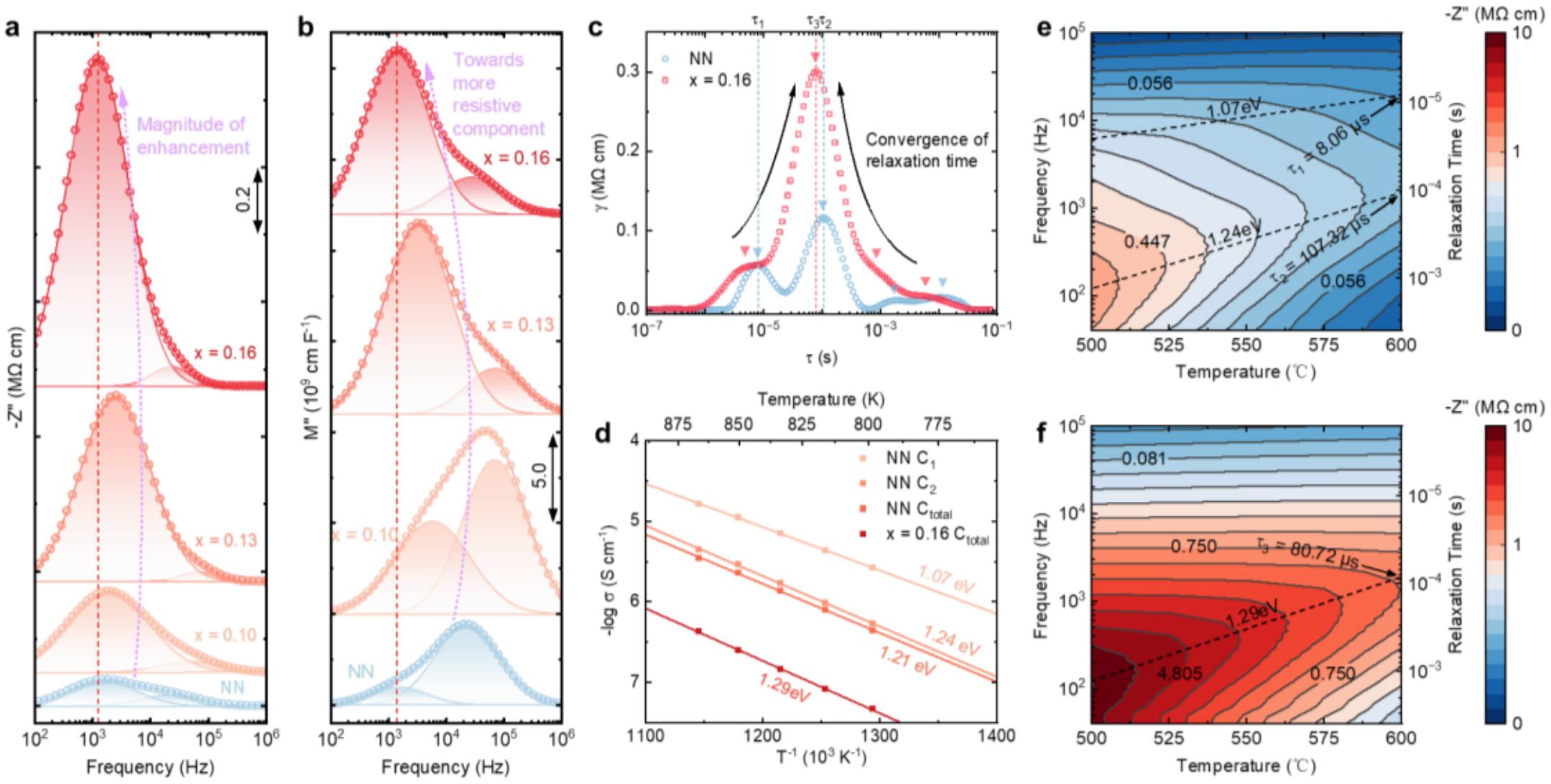

**Figure 4.** Electrical microstructure evolution in NN-$x$BCS. a) -$Z$”-frequency spectra at 600 ℃. b) $M$”-frequency spectra at 600 ℃. c) DRT analysis of NN and $x = 0.16$. d) Arrhenius plots of conduction processes in different electrical components of NN and $x = 0.16$, with the associated $E_a$ marked, respectively. -$Z$” for (e) NN and (f) $x = 0.16$ in the frequency-temperature space.

The characteristic $\tau$ extracted from DRT analysis corresponds to time constant of a resistance-capacitance (R-C) parallel circuit component in equivalent circuit fittings ($\tau = \mathrm{R} \times \mathrm{C} = 1/(2\pi \mathrm{f})$). Gaussian peaks (representing R-C network) describe the grain/grain-boundary electrical responses better than Debye peaks (single R-C parallel circuit component). Therefore, with Gaussian fitting, low frequency component being the collective grain response, and the high frequency response being the collective grain boundary response (Figure S18, Supporting Information) were extracted. This analysis revealed order-of-magnitude increases in grain resistivity with rising $x$, confirming successful suppression of leakage pathways in NN-$x$BCS (Figure 4a and Figure S19, Supporting Information). Concurrently, electrical modulus response of the material transits from grain boundary dominated to grain dominated (Figure 4b and Figure S20, Supporting Information), signifying a redistribution of capacitive regions within the material.

Critically, for $x = 0.16$, peak frequencies of the dominant components in $-Z''$ and $M''$ spectra overlapped, indicating that the collective response of the R-C networks resembling that of a single R-C component. This "unification" enhances $E_b$ by concentrating capacitive energy storage in more resistive regions of the material and improves $\eta$ by narrowing relaxation time distributions to around a single characteristic $\tau$. This electrical microstructural insight corroborates the ultrafast HRPNR switching mechanism, and provides an efficient methodology for evaluating electrical properties without requiring advanced characterization.

## 2.4 Performance Validation and Stability

With the multi-polar order strategies detailed above, we successfully achieved magnitudes of enhancement for energy storage performance in NN-$x$BCS. Validation through statistical analysis and discharge circuitry confirmed these advances while showing good thermal stability (**Figure 5**). Pristine NN exhibited significant energy loss during charge-discharge cycle, leading to an $\eta$ of only 35.6%. Whereas in the optimized samples with HRPNRs, fast response towards electric field enabled a 94.5% discharge efficiency, alongside an enhanced $E_b$ of 729 kV $cm^{-1}$ (Figure 2b and Figure 5a). Such an enhancement is manifested directly by the key energy storage performances. Quantitatively, this translated to a 6-fold, 28-fold, and 237-fold improvement in $E_b$, $W_{rec}$, and $U_F$, respectively (Figure 5b). Figure-of-merit $U_F$ (=$W_{rec}/1-\eta$) is used as an overall performance indicator for energy storage dielectrics.[39] This optimized performance places NN-0.16BCS in a substantial leading position among the recently reported state-of-the-art energy storage dielectric systems (Figure 5c).

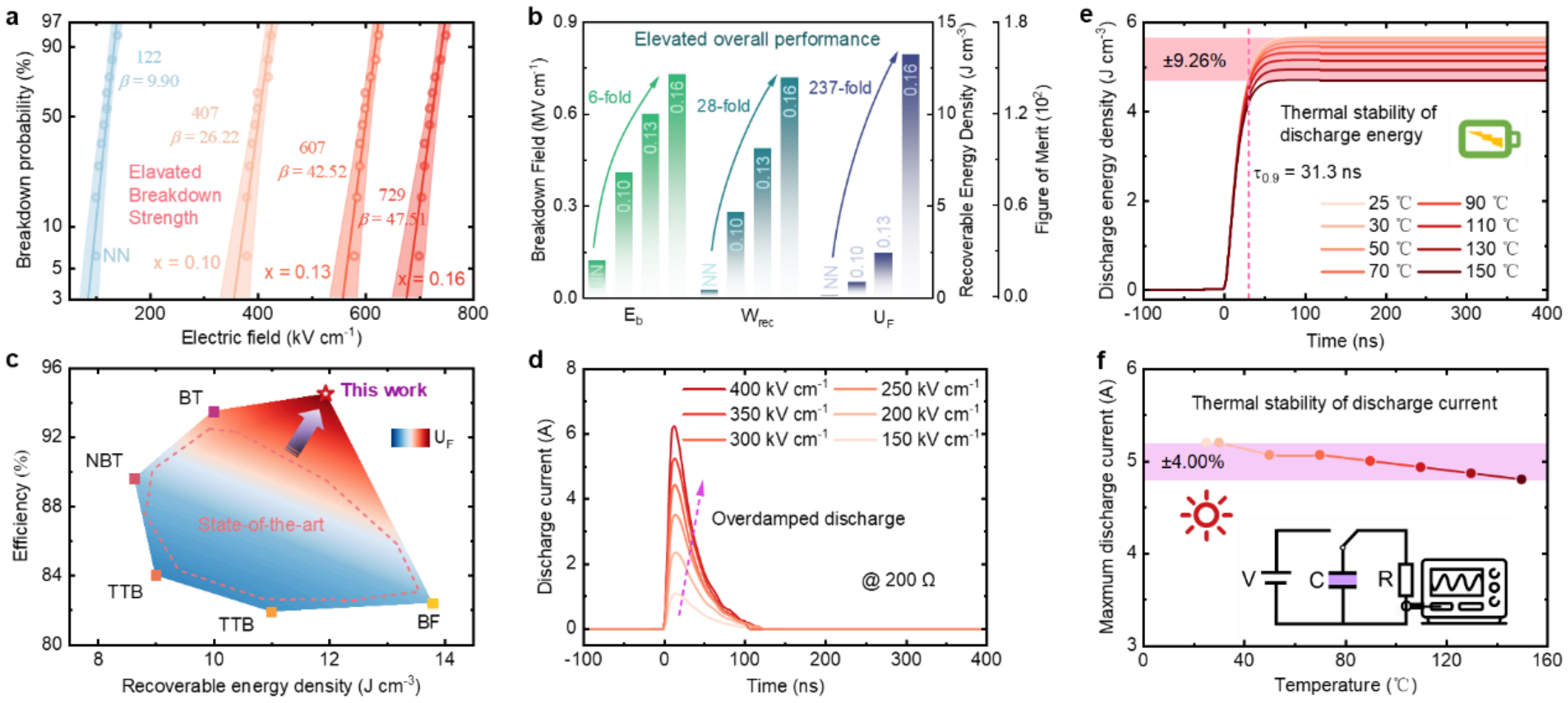

**Figure 5.** Validation of energy storage performance, discharge behavior and stability of NN-$x$BCS based capacitor. a) Weibull distribution analyses for evaluating the $E_b$. b) Evolution of $\eta$, $W_{rec}$ and $U_F$ with $x$. The increase in values is indicated with arrows and numbers. c) Comparison of energy storage performance ($W_{rec}$, $\eta$ and $U_F$) of NN-$x$BCS with current state-of-the-art bulk energy storage dielectrics.[5, 9, 17, 33, 40] d) Discharge current towards a 200 Ω load at varied electric field strength. Inset is an optical image of a $x$ = 0.16 capacitor attached to a cupper substrate. e) Thermal stability of $W_{dis}$ from 25 ℃ to 150 ℃. f) Thermal stability of peak discharge current from 25 ℃ to 150 ℃. Inset is a schematic of the charge-discharge circuit setup with a metal-insulator-metal (MIM) electrostatic capacitor made from $x$ = 0.16 as energy storage component.

Practical validation employed $x$ = 0.16 in metal-insulator-metal capacitors discharging through 200 Ω loads (Figure S21, Supporting Information). Consistent discharge profiles emerged across 150-400 kV $cm^{-1}$ fields (Figure 5d and Figure S22, Supporting Information). 90% of the discharge energy was delivered to the resistor within 31.3 ns, confirming superior discharge capability compared with state-of-the-art in the dielectric energy storage community (Figure S23, Supporting Information).[41-47] Thermal stability testing revealed exceptional consistency: discharge energy density varied < 9.3% from 25-150 ℃ (Figure 5e), while peak discharge current maintained < 4% fluctuation (Figure 5f), demonstrating operational robustness for demanding applications.

It is worth noting that the compositional range discussed in this work is limited to $x \leq 0.16$. When the doping level exceeds this threshold, the energy storage performance deteriorates, as evidenced by the reduced $W_{rec}$ and $\eta$ for $x = 0.19$ (Figure S24, Supporting Information). Therefore, we focus on the composition range up to $x = 0.16$ to illustrate the core concept of this work, while further investigation into higher doping regimes and its degradation mechanism will be pursued in future studies.

## 3. Conclusion

In summary, we report the first direct evidence of sub-angstrom electron-cloud polarization in ferroelectric materials, revealed through synchrotron XAS. Quantitative analysis resolves how this electron deformation drives lattice reorganization (0.03 Å Nb-O bond elongation, 0.025° angle distribution narrowing), establishing a dual enhancement mechanism: strengthened dipole ionicity and accelerated polarization switching. Guided by in situ phase-field simulations that confirm highly reversible domain evolution - the mesoscopic origin of high efficiency - we observed polar nano region via atomic-resolution microscopy and validated the effect of multi-polar order engineering. This hierarchical control spanning electron cloud (XAS), atomic bonds (STEM), nano-domains (phase-field) reconfigured the electrical microstructure, enabling ultrafast field response with a 95% efficiency. Crucially, using exclusively industrial-grade precursors, we deliver an eco-friendly dielectric outperforming PLZT while establishing electrical microstructure control as a universal paradigm for functional materials design.

## 4. Methods

*Phase-Field Simulations:* NN-based entropy engineered material is taken as an example by solving the TDGL equation for the temporal evolution of the polarization vector field:

$$\frac{\partial P_{\mathrm{i}}(r,t)}{\partial t} = -L\frac{\delta F}{\delta P_{\mathrm{i}}(r,t)} + \xi, \left(\mathrm{i}=1,2,3\right) \tag{1}$$

where $P_{\mathrm{i}}\left(r,t\right)$ is polarization, $L$ is the kinetic coefficient, $\xi$ is the thermal noise, and $F$ is the total free energy of the system, which is expressed as:

$$F = \iiint (f_{\mathrm{Land}} + f_{\mathrm{elas}} + f_{\mathrm{elec}} + f_{\mathrm{grad}})dV \tag{2}$$

where $V$ is the system volume. The Landau free energy density $f_{\mathrm{Land}}$ can be calculated by:

$$f_{\mathrm{Land}} = \alpha_i P_i^2 + \alpha_{ij} P_i^2 P_j^2 + \alpha_{ijk} P_i^2 P_j^2 P_k^2 + \alpha_{ijkl} P_i^2 P_j^2 P_k^2 P_l^2 \tag{3}$$

where $P_i$, $P_j$, $P_k$ and $P_l$ are polarization components. $\alpha_{\mathrm{i}}$, $\alpha_{\mathrm{ij}}$, $\alpha_{\mathrm{ijk}}$ and $\alpha_{\mathrm{ijkl}}$ are Landau coefficients. The elastic energy density can be expressed as:

$$f_{\mathrm{elas}} = \frac{1}{2} C_{\mathrm{ijkl}} (\varepsilon_{\mathrm{ij}} - \varepsilon_{\mathrm{ij}}^0)(\varepsilon_{\mathrm{kl}} - \varepsilon_{\mathrm{kl}}^0) \tag{4}$$

where $C_{\mathrm{ijkl}}$ is the elastic stiffness tensor, $\varepsilon$ and $\varepsilon^0$ are the total local strain, and the eigenstrain, respectively. The eigen strain is as follows:

$$\varepsilon_{\mathrm{ij}}^0 = Q_{\mathrm{ijkl}} P_{\mathrm{k}} P_{\mathrm{l}} \tag{5}$$

where $Q_{\mathrm{ijkl}}$ is the electrostrictive coefficient of the corresponding crystal. $x$ represents the local strain coefficient. To solve the equilibrium heterogeneous strain field $\delta\varepsilon_{\mathrm{ij}}$, a set of displacements $u_{\mathrm{i}}(x)$ have been introduced:

$$\delta\varepsilon_{ij} = \frac{1}{2}\left(u_{i,j} + u_{j,i}\right) \tag{6}$$

The gradient energy density can be expressed as:

$$f_{\mathrm{grad}} = \frac{1}{2} g_{ijkl} P_{i,j} P_{k,l} \tag{7}$$

where $g_{ijkl}$ is the gradient energy coefficient and $P_{i,j} = \frac{\partial P_i}{\partial x_j}$. The electrostatic energy density $f_{\text{elec}}$ is given by:

$$f_{\text{elec}} = f_{\text{dipole}} + f_{\text{appel}} \tag{8}$$

where $f_{\text{dipole}}$ is dipole-dipole interaction energy density due to the inhomogeneous distribution of polarization. $f_{\text{appel}}$ is an additional electrical energy density caused by the external electric field:

$$f_{\text{dipole}} = -\frac{1}{2} E_{\text{i}} P_{\text{i}} \tag{9}$$

where $E_{\text{i}}$ denotes the inhomogeneous electric field due to dipole–dipole interactions and local electric field caused by the random point defects. It is obtained by solving the electrostatic equilibrium equation given by:

$$D_{\text{i,i}} = 0 \tag{10}$$

where $D_{\text{i}}$ is the electrical displacement represented by:

$$D_{\text{i}} = \kappa_0 \kappa_{\text{ij}} E_{\text{j}} + P_{\text{i}} \tag{11}$$

where $\kappa_0$ is the dielectric permittivity of vacuum and $\kappa_{\text{ij}}$ the relative dielectric permittivity. In this part, the spectral iterative perturbation method is employed to solve Poisson’s equation. When an external electric field is applied in the global $i^{\text{th}}$ direction, an additional contribution $f_{\text{appel}}$ should be taken into consideration:

$$f_{\text{appel}} = -E_{\text{i}}^{\text{ext}} \overline{P}_{\text{i}} \tag{12}$$

where $\overline{P}_i$ is the spatial average of the $i^{\text{th}}$ component of the polarization.

The equation is solved by a semi-implicit Fourier spectral method and simulation size is $256\,\Delta x \times 256\,\Delta y \times 1\,\Delta z$ ($\Delta x$ is the number of grid points and equals 1 nm in this work). We adopt the periodic boundary condition in both the X and Y directions. We use Landau coefficients of the $NaNbO_3$ system modified for the calculation.[48] $\alpha_{1_a} = -6.5 \times 10^7$ J m $C^{-2}$, $\alpha_{11_a} = 0.9 \times 10^8$ J $m^5$ $C^{-4}$, $\alpha_{12_a} = 8.0 \times 10^8$ J $m^5$ $C^{-4}$, $\alpha_{111_a} = 3.3 \times 10^9$ J $m^9$ $C^{-6}$, $\alpha_{112_a} = -3.5 \times 10^9$ J $m^9$ $C^{-6}$, $\alpha_{123_a} = -1.0 \times 10^9$ J $m^9$ $C^{-6}$, $\alpha_{1111_a} = 3.1 \times 10^{10}$ J $m^{13}$ $C^{-8}$,

$\alpha_{1112_a} = 0.2 \times 10^{10}$ J $m^{13}$ $C^{-8}$, $\alpha_{1122_a} = 4.2 \times 10^{10}$ J $m^{13}$ $C^{-8}$, $\alpha_{1123_a} = -5.0 \times 10^{10}$ J $m^{13}$ $C^{-8}$. For the second paraelectric phase,[32] $\alpha_{1_b} = 8 \times 10^{7}(\text{Coth}(160/T)-(\text{Coth}(160/390))$ J m $C^{-2}$, $\alpha_{11_b} = -7.5 \times 10^{7}$ J $m^{5}$ $C^{-4}$, $\alpha_{12_b} = 4.26 \times 10^{8}$ J $m^{5}$ $C^{-4}$, $\alpha_{111_b} = -1.38 \times 10^{9}$ J $m^{9}$ $C^{-6}$, $\alpha_{112_b} = 2.67 \times 10^{9}$ J $m^{9}$ $C^{-6}$, $\alpha_{123_b} = -4.37 \times 10^{9}$ J $m^{9}$ $C^{-6}$, $\alpha_{1111_b} = 7.590 \times 10^{10}$ J $m^{13}$ $C^{-8}$, $\alpha_{1112_b} = -2.193 \times 10^{10}$ J $m^{13}$ $C^{-8}$, $\alpha_{1122_b} = -2.221 \times 10^{10}$ J $m^{13}$ $C^{-8}$, $\alpha_{1123_b} = 2.416 \times 10^{10}$ J $m^{13}$ $C^{-8}$. $C_{11} = 2.3 \times 10^{11}$ N $m^{-2}$, $C_{12} = 0.9 \times 10^{11}$ N $m^{-2}$, $C_{44} = 0.76 \times 10^{11}$ N $m^{-2}$, $Q_{11} = 0.160$ $m^{4}$ $C^{-2}$, $Q_{12} = -0.072$ $m^{4}$ $C^{-2}$, $Q_{44} = 0.084$ $m^{4}$ $C^{-2}$.

*Sample Fabrication:* $(1-x)NaNbO_3$-$x(Ba_{1/3}Ca_{1/3}Sr_{1/3})(Zr_{1/2}Ti_{1/2})O_3$ (NN-$x$BCS; $x$ = 0.00, 0.10, 0.13, 0.16) ceramics were synthesized via solid state reaction method with high purity raw materials of $Na_2CO_3$ (International Laboratory USA, 99.95%), $Nb_2O_5$ (Sinopharm, 99.5%), $BaCO_3$ (International Laboratory USA, 99.5%), $CaCO_3$ (International Laboratory USA, 99.5%), $SrCO_3$ (Aladdin, 99.95%), $TiO_2$ (Aladdin, 99.5%) and $ZrO_2$ (Sinopharm, 99.5%). These raw materials were weight stoichiometrically and mixed with planetary ball milling for 24 h, then calcined for 3 h at 900 ℃. The calcined powders were hand milled for 30 min before planetary milling for another 24 h. Then, 0.5 wt% polyvinyl alcohol (PVA) solution was added to the powder to facilitate pellet forming. The powders were pressed into 1-mm-thick pellet and sintered at optimized temperature, i.e., 1300 ℃ for NN, 1320 ℃ for $x = 0.10$, 1330 ℃ for $x = 0.13$ and 1340 ℃ for $x = 0.16$, to obtain dense samples. Pellets are buried in sacrificial powder during sintering to avoid volatilization during sintering.

*Structural Characterizations:* X-ray diffraction (XRD) data was collected with X-ray diffractometer (D8, Bruker, Germany) with Cu-K$\alpha$1 (1.5406 Å) radiation. Morphologies of the samples were examined with a scanning electron microscope (VEGA3, Tescan, Czech). The specimens for atomic-resolution scanning transmission electron microscopy (AC-STEM) were prepared by mechanical thinning, ultrasonic cutting, and Ar-ion thinning until electrons can penetrate the samples with a thickness below 100 nm. Atomic-scale high-angle annular dark-field (HAADF) images were obtained in STEM mode. Quantitative analysis, including contrast evaluation, lattice spacing mapping, atomic displacement (polarization), and domain angle determination, was performed using customed program written in C++ and Qt software.

*Chemical Analysis:* Inductively Coupled Plasma Optical Emission Spectroscopy (ICP-OES) was conducted with an ICP-OES instrument (5110, Agilent, USA).

*Synchrotron Experiments:* Extended X-ray absorption fine structure (EXAFS) spectra of Nb were measured in the fluorescence mode using a Lytle detector at beamline 01C1 of National Synchrotron Radiation Research Center (NSRRC) in Taiwan. The electron storage ring was operated at 1.5 GeV with a constant current of ~ 360 mA. A Si(111) Double Crystal Monochromator (DCM) was used to scan the photon energy.[49] X-ray absorption near edge structure (XANES) spectra of O were measured at beamlines MCD-A and MCD-B (Soochow Beamline for Energy Materials) of the National Synchrotron Radiation Laboratory (NSRL) using total electron yield mode. These experiments were subsets of X-ray absorption spectroscopy (XAS).

*Electrical Characterizations:* Dielectric data and impedance spectra were collected with a precision impedance analyzer (4294A, Agilent, USA). Peak fittings and visualization are performed with Z-view 2 and Origin 2023 software. DRT analyses are performed by Python scripts, with the key parameters used shown in Table S2. Activation energy $\mathrm{E_a}$ is calculated by using the Arrhenius equation:

$$R = R_0 \exp(-\mathrm{E}_a / \mathrm{kT}) \tag{13}$$

where $R_0$ is a pre-exponential factor, k is the Boltzmann constant, and T is the temperature in Kelvin. Before high voltage measurement, Au electrodes with diameters of 1 mm were sputtered on the samples of ~0.1 mm in thickness. Ferroelectric hysteresis loops and leakage current were measured with a ferroelectric tester (Precision Multiferroic II, Radiant Technologies, USA). Discharge measurement was conducted on a commercial charge/discharge platform (CFD-003, TG Technology, China).

*Weibull Distribution:* Breakdown field values are analyzed with Weibull distribution function to obtain data of statistical importance. The obtained experimental breakdown strength $E_b^{exp}$ is then fitted with Weibull distribution function:[9]

$$P(\mathrm{E}) = 1 - \exp(-(\mathrm{E} / \mathrm{E}_b) \wedge \beta) \tag{14}$$

where P(E) is the cumulative probability of electric breakdown at E. After substitute the $E_b^{exp}$ values into E, a fitted relation between P(E) and E is formed. The statistical $E_b$ is then the E for which P(E) is 63.2%. Parameter $\beta$ is the evaluator for the reliability of the data. A larger β suggest a more reliable fitting of the $E_b$.

*Molar Configuration Entropy Calculation:* The molar configuration entropy ($\mathrm{S_{config}}$) of NN-$x$BCS is calculated by equation:[50]

$$S_{config} = -R\left[\left(\sum\nolimits_{i=1}^{N} x_i \ln x_i\right)_{cation-site} + \left(\sum\nolimits_{j=1}^{M} x_j \ln x_j\right)_{anion-site}\right] \tag{15}$$

where $R$ is the ideal gas constant; $N$ and $M$ are the total number of ion species on the cation and anion sites, respectively; $x_i$ and $x_j$ are the molar fraction of $i$ and $j$ ion on the sites, respectively. For NN-$x$BCS, the anion term is zero, and only cation term has influence over the $S_{conFigure}$ Based on Equation (3), the entropy of NN-$x$BCS is 0R, 0.83R, 1.01R and 1.17R for NN, $x = 0.10$, 0.13 and 0.16, respectively. The classification of material system based on $S_{config}$ is: 1) material with $S_{config} \leq 1\mathrm{R}$ is low entropy system; 2) material with $1\mathrm{R} < S_{config} < 1.5\mathrm{R}$ is medium entropy system; and 3) material with $S_{config} \geq 1.5\mathrm{R}$ is high entropy system. Thus, NN and $x = 0.10$ are low entropy, $x = 0.13$ and 0.16 are medium entropy.

*Tolerance Factor Calculation:* The stability and distortion of the perovskite structure may be evaluated using the Goldschmidt tolerance factor:

$$t = \frac{r_A + r_o}{\sqrt{2}(r_B + r_O)} \tag{16}$$

where $\mathrm{r_A}$, $\mathrm{r_B}$, and $\mathrm{r_O}$ are the ionic radii of A, B, and O ions, respectively.[51] When $\mathrm{t} = 1$, a highly symmetric cubic phase is stabilised. When $\mathrm{t} < 1$, the A-site ion is too small to support the cubic lattice, and the $BO_6$ octahedra rotate or tilt to stabilise the structure. When $\mathrm{t} > 1$, the B site ion is small for octahedral coordination and may displace off centre generating a spontaneous polarisation.[52]

## Acknowledgments

This work was supported by the National Key R&D Program of China (2021YFB3201100), Shenzhen Science and Technology Program (JCYJ20240813162024031). The authors thank NSRL beamlines MCD-A and MCD-B (Soochow Beamline for Energy Materials) for beamtime. The authors thank the beamline BL01C at the National Synchrotron Radiation Center, Hsinchu, Taiwan for beamtime. Yongbo Fan appreciate Prof. He Qi for helpful discussions. The authors acknowledge Mr. Yaping Li from Scientific Compass (www.shiyanjia.com) for support with the ICP-OES analysis. The authors acknowledge Herr Loeffler and Shutterstock.com for the image used in Figure 1.

## Conflict of Interest

Yongbo Fan and Haitao Huang are co-inventors on a patent application related to the materials and applications reported in this work. All remaining authors declare no conflict of interest.

# Supporting Information

Supporting Information is available from the Wiley Online Library or from the author.

# Multi-polar Order Engineering Enables Near-ideal Efficiency in Lead-free Energy Storage Perovskite

ToC figure

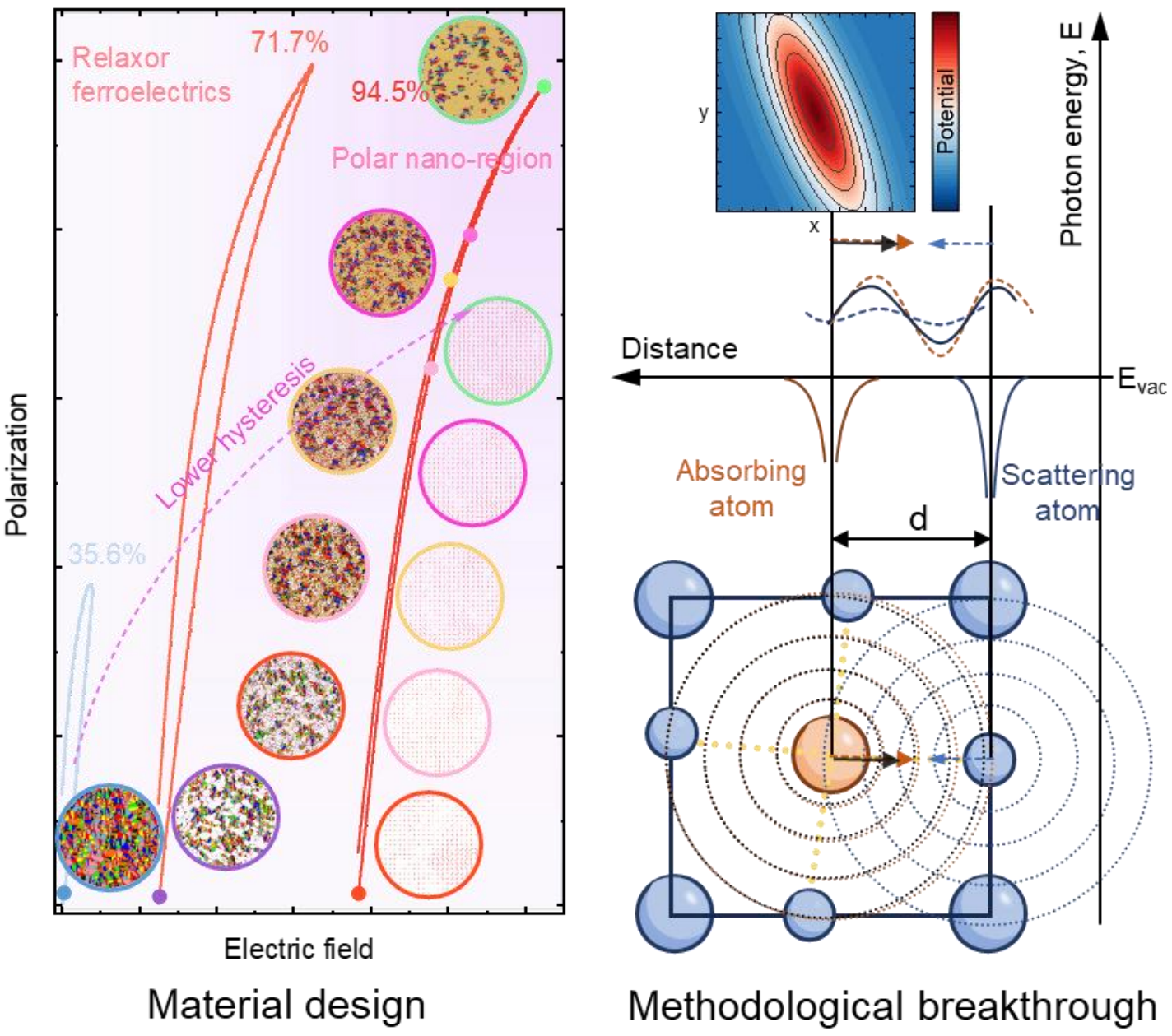